\documentclass[aps,prd, amsmath, twocolumn, amssymb,superscriptaddress, aps, physrev]{revtex4-2}
\usepackage{graphicx,amsmath,amsfonts,amssymb,xr}
\usepackage{epsfig, color, dsfont, upgreek, physics}
\usepackage{mathrsfs}
\usepackage{mathtools}
\usepackage{bbold}
\usepackage{comment}
\usepackage{braket}
\usepackage{cancel}
\usepackage{lipsum}
\usepackage{soul}
\usepackage{bm}
\usepackage{appendix}
\usepackage{booktabs}
\usepackage{physics}
\usepackage{cmds}

\usepackage[bookmarks=true,colorlinks,linkcolor=OrangeRed,urlcolor=NavyBlue,citecolor=RoyalBlue]{hyperref}
\DeclareMathAlphabet{\mathbbold}{U}{bbold}{m}{n}
\usepackage[capitalise]{cleveref}
\Crefname{figure}{Fig.}{Figs.}
\Crefname{section}{Sec.}{Secs.}
\crefname{appendix}{App.}{Apps.}
\Crefname{appendix}{App.}{Apps.}
\crefname{subappendix}{App.}{Apps.}
\Crefname{subappendix}{App.}{Apps.}
\crefname{subsubappendix}{App.}{Apps.}
\Crefname{subsubappendix}{App.}{Apps.}
\usepackage[dvipsnames]{xcolor}
\usepackage[inline]{enumitem}
\setlist[enumerate]{label=(\roman*)}
\usepackage{parskip}
\usepackage{orcidlink} 
\usepackage{pgfplots}
\pgfplotsset{compat=1.18}

\definecolor{applegreen}{rgb}{0, 0.5, 0.0}

\definecolor{mygreen}{rgb}{0,0.5,0}
\definecolor{myblue}{rgb}{0,0,0.75}
\definecolor{mymagenta}{cmyk}{0,1,0,0.12}

\usepackage{orcidlink}
\newcommand{\orcidPietro}{\orcidlink{0000-0001-5279-7064}}
\newcommand{\orcidGiovanni}{\orcidlink{0000-0002-9073-8978}}
\newcommand{\orcidEmil}{\orcidlink{0009-0002-4072-2801}}
\newcommand{\orcidLena}{\orcidlink{0000-0001-5022-9506}}
\newcommand{\orcidKarl}{\orcidlink{0000-0002-1574-7591}}
\newcommand{\orcidCarlo}{\orcidlink{0009-0007-1137-5376}}
\newcommand{\orcidCristina}{\orcidlink{0000-0002-2164-6711}}

\newcommand{\DFA}{\affiliation{Dipartimento di Fisica e Astronomia "G. Galilei", Università di Padova, I-35131 Padova, Italy}}
\newcommand{\PQTC}{\affiliation{Padua Quantum Technologies Research Center (Padua QTech), Università di Padova, I-35131 Padova, Italy}}
\newcommand{\INFNPD}{\affiliation{Istituto Nazionale di Fisica Nucleare (INFN), Sezione di Padova, I-35131 Padova, Italy}}
\newcommand{\MPQ}{\affiliation{Max Planck Institute of Quantum Optics, 85748 Garching, Germany}}
\newcommand{\MCQST}{\affiliation{Munich Center for Quantum Science and Technology (MCQST), 80799 Munich, Germany}}
\newcommand{\TRA}{\affiliation{Transdisciplinary Research Area "Building Blocks of Matter and Fundamental Interactions" (TRA Matter) and Helmholtz Institute for Radiation and Nuclear Physics (HISKP), University of Bonn, 53115 Bonn, Germany}}
\newcommand{\CYPRUS}{\affiliation{Computation-Based Science and Technology Research Center, The Cyprus Institute, 20 Kavafi
Street, 2121 Nicosia, Cyprus}}

\newcommand{\SSTSA}{\affiliation{SwissScientific Technologies SA, rue du Rhône 59, CH-1204 Geneva, Switzerland}}
\newcommand{\NYUAD}{\affiliation{Division of Science, New York University Abu Dhabi, Abu Dhabi, UAE}}
\newcommand{\NIPS}{\affiliation{NiPS Laboratory, INFN and Dipartimento di Fisica e Geologia, University of Perugia, via A. Pascoli, I-06100 Perugia, Italy}}

\begin{document}
\title{Updated Results of 3+1D Hamiltonian Lattice Gauge Theories with a \texorpdfstring{$\theta$}{theta}-Term}
\author{Emil Otis Rosanowski~\orcidEmil}\email{rosanowski@hiskp.uni-bonn.de}\TRA
\author{Giovanni Cataldi~\orcidGiovanni}\MPQ\MCQST
\author{M. Cristina Diamantini~\orcidCristina}\NIPS
\author{Lena~Funcke~\orcidLena}\TRA
\author{Karl Jansen~\orcidKarl}\CYPRUS
\author{Pietro Silvi~\orcidPietro}\DFA \PQTC \INFNPD
\author{Carlo A. Trugenberger~\orcidCarlo}\NYUAD\SSTSA

\date{\today}

\begin{abstract}
Simulating the topological $\theta$-term of (3+1)D lattice gauge theories is difficult for 
Monte Carlo methods due to the sign problem, but can be performed using Hamiltonian approaches such as tensor networks, neural quantum states, and quantum simulations. 
We revisit the Hamiltonian formulation of the (3+1)D lattice $\theta$-term derived in 
\href{https://journals.aps.org/prd/abstract/10.1103/PhysRevD.104.034504}{[PRD \textbf{104}, 034504 (2021)]} via the transfer-matrix method and correct it by including a previously omitted term proportional to $\theta^{2}$. 
We compare the resulting lattice Hamiltonian with the one obtained by directly discretizing the continuum Hamiltonian and show that both agree in the naive continuum limit. 
For a pure compact U(1) lattice gauge theory on a single cube, we exactly diagonalize both Hamiltonians and compute observables, including the topological charge and susceptibility.
Finally, we discuss a recent proposal that, in the presence of a $\theta$-term, compact QED admits a strong-coupling continuum limit described by a string theory.
\end{abstract}

\maketitle

\section{Introduction}
Markov chain Monte Carlo (MCMC) simulations of lattice gauge theories (LGTs) have been remarkably successful at computing non-perturbative properties of the fundamental interactions~\cite{Aoki2020FLAGReview2019}. 
In certain parameter regimes, however, they encounter the sign problem, which rules out simulations of, e.g., large baryon chemical potentials and topological $\theta$-terms~\cite{Troyer2005ComputationalComplexityFundamental, Gattringer2016ApproachesSignProblem}.
In addition, MCMC relies on Euclidean spacetime, which prevents a direct simulation of real-time dynamics. 
Hamiltonian approaches can avoid both problems.
For instance, tensor networks (TN) do not suffer from the sign problem and have been used to simulate LGTs in sign-problem-afflicted regimes, including topological $\theta$-terms in (1+1)D~\cite{Byrnes2002DensityMatrixRenormalization, Buyens2017FiniterepresentationApproximationLattice, Funcke2020TopologicalVacuumStructure} and finite density in (3+1)D~\cite{Magnifico2021LatticeQuantumElectrodynamics}, and they have recently been applied to a non-Abelian LGT in (3+1)D~\cite{Jha:2026luy}.
In parallel, neural quantum states (NQS) have emerged as a complementary variational approach for LGTs in more than one spatial dimension~\cite{Luo2022GaugeEquivariantNeural, Chen2022Simulating2+1DLattice, Spriggs2026AccurateGroundStates, Rouxinol2026NeuralQuantumStates}.
Finally, quantum simulations offer a route to overcome MCMC's limitations in the long run. 
First proof-of-concept simulations of Abelian and non-Abelian gauge theories have been carried out in (1+1)D and (2+1)D, and schemes for (3+1)D simulations have been proposed (see, e.g., Refs.~\cite{DiMeglio2024QuantumComputingHighEnergy, Funcke2023ReviewQuantumComputing, Bauer2023QuantumSimulationHighEnergy, Bauer2023QuantumSimulationFundamental, Davoudi2026TowardQuantumComputing} for recent reviews).

Topological terms in (1+1)D~\cite{Coleman1976MoreMassiveSchwinger} and (2+1)D~\cite{Deser1982ThreeDimensionalMassiveGauge, Deser1982TopologicallyMassiveGauge, Witten2016ThreeLecturesTopological} have been studied in both the Lagrangian and the Hamiltonian formulations. 
For a long time, however, the $\theta$-term of (3+1)D LGTs was treated only in the Lagrangian formulation (see Ref.~\cite{Alexandrou2020ComparisonTopologicalCharge} for a review). 
In 2021, some of the present authors closed this gap in Ref.~\cite{Kan2021Investigating3+1DTopological} (see also Ref.~\cite{Kan2022ThetaTermLattice}).
Starting from the lattice Lagrangian of Ref.~\cite{DiVecchia1981PreliminaryEvidenceUA1}, they used the transfer-matrix method~\cite{Creutz1977GaugeFixingTransfer} to derive the $\theta$-term of generic (3+1)D (non-)Abelian LGTs in the Hamiltonian formulation. 
They also studied a pure compact U(1) theory on a single cube with exact diagonalization. 
Since then, Hamiltonian methods for LGTs have developed rapidly, and 2026 has seen renewed interest in the (3+1)D $\theta$-term. 
In particular, Ref.~\cite{Hidalgo2026LatticeQuantumChromodynamics} included a $\theta$-angle in a framework for quantum simulations of (3+1)D lattice QCD.
Moreover, two papers appearing simultaneously with the present one study the $\theta$-term in (3+1)D SU(2) LGT using exact diagonalization~\cite{Cataldi2026Simulating3+1DSU2} and in (3+1)D SU(3) LGT using NQS~\cite{Lin2026SU3YangMillsTheta}.

These works obtain the lattice Hamiltonian with a $\theta$-term along two different routes.
Ref.~\cite{Hidalgo2026LatticeQuantumChromodynamics} discretizes the continuum Hamiltonian directly, whereas Ref.~\cite{Kan2021Investigating3+1DTopological} derives the lattice Hamiltonian from the lattice Lagrangian via the transfer matrix, as described above.
The two routes lead to different lattice Hamiltonians.
Moreover, the derivation of Ref.~\cite{Kan2021Investigating3+1DTopological} omitted a term proportional to $\theta^{2}$.
We noticed this omission independently and at the same time as the authors of Refs.~\cite{Hidalgo2026LatticeQuantumChromodynamics, Lin2026SU3YangMillsTheta}.

In this paper, we revisit the Hamiltonian formulation of the (3+1)D $\theta$-term in light of these developments and provide four updates.
First, we correct the transfer-matrix derivation in Ref.~\cite{Kan2021Investigating3+1DTopological} and show that the $\theta^{2}$-term appears both in the continuum (\cref{sec:TheContinuum}) and on the lattice (\cref{sec:TransferMatrix}).
Second, we show that the lattice Hamiltonians from the two routes agree in the \emph{naive} continuum limit (\cref{sec:NaiveContinuumLimit}).
Third, we repeat the exact-diagonalization study of Ref.~\cite{Kan2021Investigating3+1DTopological} for both lattice Hamiltonians and extend it to new observables, including the topological susceptibility (\cref{sec:EDresults}).
Fourth, we discuss the recent theoretical proposal of Ref.~\cite{Diamantini2026UniversalConfiningStrings}, according to which, in the presence of a $\theta$-term, compact QED has a continuum limit at \emph{strong} coupling that describes a string theory (\cref{sec:ContinuumLimit}).
We will test this proposal numerically in an upcoming publication.
Finally, we summarize our results and give an outlook in \cref{sec:Conclusions}.

\section{\texorpdfstring{3+1D $\theta$-term in the continuum}{3+1D theta-term in the continuum}} \label{sec:TheContinuum}
\subsection{Gauge group, generators, and normalization}
\label{sec:conventions_group}
We treat the Abelian and non-Abelian cases in parallel throughout. Let $G$ be
the gauge group, either $\mathrm{U}(1)$ or $\mathrm{SU}(N_{c})$, and let
$\{\lambda^{b}\}_{b=1}^{\Ngen}$ be a basis of Hermitian generators of its Lie
algebra, normalized as
\begin{equation}
  \Ngen\!=\!
  \begin{cases}
    1, & G=\mathrm{U}(1),\\[2pt]
    N_{c}^{2}-1, & G=\mathrm{SU}(N_{c}),
  \end{cases}
  \quad \Tr\!\qty[\lambda^{b}\lambda^{b'}]\!=\!\delta^{bb'}.
  \label{eq:generator_norm}
\end{equation}
For $\mathrm{U}(1)$ the single generator is $\lambda\equiv1$, and we set $N_{c}\!\equiv\!1$, so that $\Tr\mathbb{1}\!=\!N_{c}$ for both groups.
For $\mathrm{SU}(N_{c})$, we emphasize that \cref{eq:generator_norm} is \emph{not} the Gell-Mann normalization: following ~\cite{Kan2021Investigating3+1DTopological}, our generators are $\lambda^{b}=\lambda^{b}_{\rm{GM}}/\sqrt{2}$, \idest\ $\sqrt{2}$ times the generators of the usual normalization $\Tr\!=\!\tfrac12\delta^{bb'}$.
With this choice, every expression below --- including the lattice construction of \cref{sec:TransferMatrix} and its continuum limit in \cref{sec:NaiveContinuumLimit} --- takes an identical form for both Abelian and non-Abelian gauge groups, with no group-dependent factors of two: the group enters only through $\Ngen$, $\Ncol$, and through the presence or absence of the commutator in \cref{eq:Fdef}.

The gauge field and field strength are
\begin{equation}
\begin{aligned}
  \vecpot_{\mu}&=\sum_{b}\vecpot_{\mu}^{b}\gen^{b},\\
  \fstr_{\mu\nu}&=\partial_{\mu}\vecpot_{\nu}-\partial_{\nu}\vecpot_{\mu}
             +\iu\comm{\vecpot_{\mu}}{\vecpot_{\nu}}
  =\sum_{b}\fstr_{\mu\nu}^{b}\gen^{b},
  \end{aligned}
  \label{eq:Fdef}
\end{equation}
where $\comm{\vecpot_{\mu}}{\vecpot_{\nu}}\!=\!0$ for $\gaugegroup\!=\!\mathrm{U}(1)$.
Note that the coupling $\coupling$ does \emph{not} appear in \cref{eq:Fdef}: we work in the normalization where $\coupling$ is carried entirely by the prefactor of the action, equivalently $\covD_{\mu}\!=\!\partial_{\mu}+\iu \vecpot_{\mu}$, so that the lattice link variables of \cref{sec:TransferMatrix} read $U_{\vecsite, i}=\exp[\iu \lspace \vecpot_{i}]$ with no explicit $\coupling$
\footnote{This is a choice of normalization. With the canonically normalized field $\vecpot^{\rm c}_{\mu}=\vecpot_{\mu}/\coupling$ one has $U_{\vecsite,i}=\exp[\iu \coupling\lspace \vecpot^{\rm c}_{i}]$, as in Ref.~\cite{Kan2021Investigating3+1DTopological} and, up to the sign convention of $\vecpot$, in Ref.~\cite{Kaplan2020GaussLawDuality}; the $\theta$-coupling then reads $\coupling^{2}\theta/4\pi^{2}$ and the lattice electric field of \cref{eq_lattice_electricfield} obeys $\eleE\to-(\lspace^{2}/\coupling)\efield^{\rm c}$ with $\efield^{\rm c}=\efield/\coupling$, which is, up to the sign, the relation $\eleE=(\lspace^{2}/\coupling)\efield$ quoted in Ref.~\cite{Kan2021Investigating3+1DTopological} [Eq.~(1) of Ref.~\cite{Kaplan2020GaussLawDuality} in three spatial dimensions]. 
The lattice Hamiltonian is identical in both normalizations.}.

\subsection{Conventions}
We use the mostly-minus metric $\metric_{\mu\nu}=\mathrm{diag}(+,-,-,-)$ with $\levi^{0123}=+1$, and, for each color component $b$,
\begin{equation}
\begin{aligned}
  \fstr^{b}_{0i}&=\efield^{b}_i,&
  \fstr^{b}_{ij}&=\!-\levi_{ijk}\bfield^{b}_k,&
  \dualfstr^{b\,\mu\nu}&=\tfrac12\,\levi^{\mu\nu\rho\sigma}\fstr^{b}_{\rho\sigma},
\end{aligned}
\end{equation}
so that $\sum_b \fstr^{b}_{\mu\nu}\dualfstr^{b\,\mu\nu}\!=\!-4\sum_b\vefield^{b}\!\cdot\!\vbfield^{b}$.
We work in the temporal gauge $\vecpot^{0}=0$, where
\begin{equation}
\begin{aligned}
\fstr^{b}_{0i}&=\partial_0 \vecpot^{b}_i,&
\efield^{b}_i&=\dot \vecpot^{b}_i ,
\end{aligned}
  \label{eq:EdotA}
\end{equation}
for both gauge groups, since the commutator term in \cref{eq:Fdef} drops out of $\fstr_{0i}$ when $\vecpot_{0}=0$.

Unless stated otherwise, this section is Minkowskian. 
The transfer-matrix construction of \cref{sec:TransferMatrix} is Euclidean; the Wick rotation is made explicit there.
The $\theta$-term is taken in the standard topological normalization,
\begin{equation}
  \action_{\theta}\!=\!\frac{\theta}{16\pi^{2}}\!\!
  \int\!\rmd^{4}x\sum_{b} \fstr^{b}_{\mu\nu}\dualfstr^{b\,\mu\nu}\!=\!-\!\int\! \rmd^{4}x\frac{\theta}{4\pi^2}
   \sum_{b}\vefield^{b}\!\cdot\!\vbfield^{b},
  \label{eq:normalisation}
\end{equation}
which differs on the two considered gauge groups: for $\gaugegroup\!=\!\mathrm{SU}(\Ncol)$, it coincides with $\frac{\theta}{8\pi^{2}}\int\Tr\!\qty[\fstr\wedge \fstr]$ evaluated with generators normalized to $\tfrac12\delta^{bb'}$; for $\gaugegroup\!=\!\mathrm{U}(1)$, it corresponds to $\frac{\theta}{8\pi^{2}}\int \fstr\wedge \fstr$.
In both cases, the associated topological charge $\topcharge$, with $\action_{\theta}=\theta\topcharge$, is integer-valued and $\theta$ has period $2\pi$ \footnote{For $\mathrm{SU}(\Ncol)$, this holds on any closed four-manifold. For $\mathrm{U}(1)$, the instanton number is integral on spin manifolds.}.

\subsection{Derivation of the canonical Hamiltonian}
The Lagrangian density is
\begin{equation}
  \Lag \;=\; \frac{1}{2\coupling^{2}}\sum_{b}\bigl((\vefield^{b})^{2}-(\vbfield^{b})^{2}\bigr)
  \;-\;\frac{\theta}{4\pi^2}\sum_{b}\vefield^{b}\!\cdot\!\vbfield^{b},
  \label{eq:lagrangian}
\end{equation}
which reduces to $-\frac{1}{4\coupling^{2}}\sum_b \fstr^{b}_{\mu\nu}\fstr^{b\,\mu\nu}
\!=\!-\!\frac{1}{4\coupling^{2}}\Tr\!\qty[\fstr_{\mu\nu}\fstr^{\mu\nu}]$ plus \cref{eq:normalisation}.
Using \cref{eq:EdotA}, $\partial \efield^{b'}_j/\partial\dot \vecpot^{b}_i=\delta^{bb'}\delta_{ij}$, hence
\begin{equation}
  \canmom^{b}_{i}\;=\;\frac{\partial \Lag}{\partial \dot \vecpot^{b}_{i}}
  \;=\;\frac{1}{\coupling^{2}}\,\efield^{b}_{i}\;-\;\frac{\theta}{4\pi^2}\,\bfield^{b}_{i}.
  \label{eq:momentum}
\end{equation}
So, at $\theta\neq0$, the canonical momentum $\canmom^{b}_{i}$ --- which is
what the lattice construction of \cref{sec:TransferMatrix} quantizes --- is no longer proportional to  the physical electric field, which instead reads
\begin{equation}
  \efield^{b}_{i}=\coupling^{2}\qty(\canmom^{b}_{i}+
  \frac{\theta}{4\pi^2}\bfield^{b}_{i}).
  \label{eq_physical_electric_op}
\end{equation}
The Hamiltonian density is $\Ham=\sum_{b}\canmom^{b}\!\cdot\!\dot{\vvecpot}^{b}-\Lag$ and, if  written in terms of the physical electric and magnetic fields, it reads
\begin{equation}
  \Ham\;=\;\frac{1}{2\coupling^{2}}\sum_{b}\bigl((\vefield^{b})^{2}+(\vbfield^{b})^{2}\bigr).
  \label{eq:Hphys}
\end{equation}
The $\theta$-term cancels identically, and all $\theta$-dependence resides in the identification \cref{eq_physical_electric_op} of the canonical variable.
Equivalently, in canonical variables,
\begin{equation}
\Ham\;=\;\frac{\coupling^{2}}{2}\sum_{b}
        \qty[\canmom^{b}+\frac{\theta}{4\pi^2}\,\bfield^{b}]^{\!2}
        \;+\;\frac{1}{2\coupling^{2}}\sum_{b}(\vbfield^{b})^{2},
  \label{eq:Hcanonical}
\end{equation}
and, expanding,
\begin{equation}
\begin{split}
  \Ham=&\frac{\coupling^{2}}{2}\sum_{b}(\vb*{\canmom}^{b})^{2}
        +\frac{\coupling^{2}\theta}{4\pi^2}\sum_{b}\vb*{\canmom}^{b}\!\cdot\!\vbfield^{b}
        \\\phantom{\Ham\;=\;}&\;+\;\frac{1}{2}\left(\frac{1}{\coupling^{2}}
        +\frac{\coupling^{2}\theta^{2}}{16\pi^4}\right)\sum_{b}(\vbfield^{b})^{2}.
\end{split}
  \label{eq:continuumHamiltonian}
\end{equation}
\Cref{eq:lagrangian,eq:continuumHamiltonian} take the same
form for Abelian and non-Abelian gauge groups alike (see the discussion around \cref{eq:generator_norm}), and the same holds for the lattice construction
derived below.

The continuum Hamiltonian in \cref{eq:continuumHamiltonian} can be translated to the lattice in two ways, which we present in \cref{sec:TransferMatrix} and call \emph{route one} and \emph{route two}, respectively.
In route one, we start from the lattice Lagrangian with a $\theta$-term and derive the lattice Hamiltonian via the transfer-matrix method, following and correcting Ref.~\cite{Kan2021Investigating3+1DTopological}. 
This yields \cref{eq_theta_corrections}, whose electric and $\theta$-dependent terms combine into the square of the lattice electric field, \cref{eq_lattice_square}, the lattice counterpart of \cref{eq:Hcanonical}.
In route two, we discretize \cref{eq:continuumHamiltonian} directly, as in Ref.~\cite{Hidalgo2026LatticeQuantumChromodynamics}, yielding \cref{eq_theta_from_continuum}.
Both lattice Hamiltonians contain a term proportional to $\theta^{2}$, but they discretize it differently: in route one, it is the square of the lattice magnetic field, whereas in route two, it rescales the plaquette coefficient.
In \cref{sec:NaiveContinuumLimit}, we show that both lattice Hamiltonians reproduce \cref{eq:continuumHamiltonian} in the naive continuum limit.

\section{\texorpdfstring{Corrected 3+1D Lattice $\theta$-Term Derivation Using the Transfer Matrix}{Corrected 3+1D Lattice theta-Term Derivation Using the Transfer Matrix}}
\label{sec:TransferMatrix}
In this section, we derive the lattice Hamiltonian with a $\theta$-term along the two routes introduced in \cref{sec:TheContinuum}.
For route one, we construct the lattice action (\cref{sec:LatticeAction}), derive its transfer matrix (\cref{sec:TransferMatrixDerivation}), and extract the lattice Hamiltonian (\cref{sec:RouteOneHamiltonian}).
For route two, we discretize the continuum Hamiltonian directly (\cref{sec:RouteTwo}).

\subsection{Route one: lattice action}
\label{sec:LatticeAction}

Following Ref.~\cite{Kan2021Investigating3+1DTopological}, route one starts from the lattice action with a $\theta$-term.
We consider a four-dimensional cubic lattice with periodic boundary conditions.
For the Wick rotation, we use the conventions
\begin{align}
        \eutime &= \iu t, &
        \partial_t&= \iu\partial_\eutime, &
        \efield^b_i &= \partial_t \vecpot^b_i = \iu\, \efieldE{b}_i,
\end{align}
leading to the Euclidean action
\begin{equation}
    \begin{aligned}
        \action_{\mathrm{E}}&\!=\!\int\!\!\rmd\eutime\,\rmd^3x\sum_{b}\!
        \qty[\tfrac{1}{2\coupling^2}\big[(\vefield^{\mathrm{E},b})^2\!+\! (\vbfield^{b})^2]\!+\!\tfrac{\iu\theta}{4\pi^2}\vefield^{\mathrm{E},b}\cdot \vbfield^b].
    \end{aligned}
\end{equation}
Using the plaquette in the $(\mu,\nu)$ plane,
\begin{equation}
        U_{\vecsite,\mu\nu}\!=\! U_{\vecsite,\mu}U_{\vecsite+\hat{\mu},\nu}U^\dg_{\vecsite+\hat{\nu},\mu}U^\dg_{\vecsite,\nu}
        \!=\!\rme^{\iu a_\mu a_\nu \fstr_{\mu\nu}\!+\!\Ord{a^3}},
\end{equation}
where $a_{0}$ is the temporal and $a_{i}\!=\!\lspace$ ($i\!=\!1,2,3$) the spatial lattice spacing, one discretizes to
\begin{equation}
\begin{split}
        &\Tr{\left( U_{\vecsite,0i}-U_{\vecsite,0i}^\dg \right)\left( U_{\vecsite,jk}-U_{\vecsite,jk}^\dg \right)}\\
        &\quad\approx\left( 2\iu \lspace \tspace \fstr_{0i} \right)\left( 2\iu \lspace^{2} \fstr_{jk} \right)
        \rightarrow-4\lspace^3\tspace\sum_b \fstr_{0i}^b \fstr_{jk}^b\,.
\end{split}
\end{equation}
Finally, with $\bfield^b_i\!=\!-\!\sum_{j<k}\levi_{ijk}\fstr^b_{jk}$, the lattice action is
\begin{equation}
\begin{split}
    \action_{\rm latt} &= \action_{\rm W}+\frac{\iu\theta}{16\pi^2}\sum_{\vecsite,i, j<k}\levi_{ijk}\\
    &\quad\times\Tr{\left( U_{\vecsite,0i}-U_{\vecsite,0i}^\dg \right)\left( U_{\vecsite,jk}-U_{\vecsite,jk}^\dg \right)}\,,
    \end{split}
\end{equation}
with $\action_{\rm W}$ the Wilson action.

\subsection{Route one: transfer matrix}
\label{sec:TransferMatrixDerivation}
From now on, we switch to the Hamiltonian formulation, the time direction is no longer part of the lattice.
Accordingly, the fields in the Hamiltonian density become Hamiltonian operators. 
Correspondingly, we are left on a generic three-dimensional cubic spatial lattice of $\Nsites\!=\!\Lext{1}\Lext{2}\Lext{3}$ sites with indices $\vecsite\!=\!(\site[1],\site[2],\site[3])$, with periodic boundary conditions; spatial directions are labeled $i,j,k\in\{1,2,3\}$. 
Each link $(\vecsite,i)$ hosts momentum operators $\elmom_{\vecsite,i}^{b}$, $b=1,\dots,\Ngen$, and parallel transporters $\para_{\vecsite,i}^{\alpha\beta}$ with fundamental indices $\alpha,\beta$, satisfying
\begin{equation}
  \comm{\elmom^{b}_{\vecsite,i}}{\para_{\vecsite',i'}}
  =-\delta_{\vecsite\vecsite'}\delta_{ii'}\,\gen^{b}\para_{\vecsite,i}.
  \label{eq:lattice_commutator}
\end{equation}
From the lattice action, we construct the transfer matrix $\transfer$, whose matrix elements between consecutive time slices read 
\begin{equation}
    \begin{split}
    &\bra{U'}\transfer\ket{U}= \rme^{\gausscoef{t}\sum_{\vecsite,i}\Tr{U'_{\vecsite,i}U_{\vecsite,i}^\dg+U'^\dg_{\vecsite,i}U_{\vecsite,i}}}\\
    &\times \rme^{-\frac{\iu\theta}{16\pi^2}\sum_{\vecsite,i, j<k}\levi_{ijk}\Tr{( U_{\vecsite,0i}-U_{\vecsite,0i}^\dg )( U_{\vecsite,jk}-U_{\vecsite,jk}^\dg )}}\\
    &\times \rme^{\gausscoef{s}\sum_{\vecsite,j<k}\Tr{U_{\vecsite,jk}+U_{\vecsite,jk}^\dg}},
\end{split}
\label{eq:transfer_matrix_elements}
\end{equation}
where $\ket{U'}$ and $\ket{U}$ denote the link configurations on the later and earlier time slices, respectively, and $\gausscoef{t}\equiv\lspace/(2\coupling^{2}\tspace)$ and $\gausscoef{s}\equiv\tspace/(2\coupling^{2}\lspace)$ are the coefficien ts of the temporal and spatial plaquettes of the Wilson action $\action_{\rm W}$.
We introduce the operators $\rot_{\vecsite,i}$ rotating one link,
\begin{align}
    \rot_{\vecsite,i}(\grpel_{\vecsite,i})\ket{U}&=\ket{U'},&
    \ket{U'_{\vecsite,i}}&= \ket{\grpel_{\vecsite,i}U_{\vecsite,i}},
\end{align}
such that only $\ket{U_{\vecsite,i}}$ is changed in $\ket{U}$, with
\begin{align}
    \grpel_{\vecsite,i}&\!=\!\rme^{\iu\sum_b \gpar_{\vecsite,i}^b\gen^b}\!\in\!\gaugegroup,&
    \rot_{\vecsite,i}(\grpel_{\vecsite,i})&\!=\!\rme^{\iu\sum_b \gpar^b_{\vecsite,i}\elmom^b_{\vecsite,i}}\,,
    \label{eq:rotation_operator}
\end{align}
where $\gpar^b_{\vecsite, i}\in\mathbb{R}$ are the group parameters and the group generators are normalized as above.
Using these, the transfer matrix becomes
\begin{equation}
    \begin{split}
        \transfer=&\rme^{\gausscoef{s}\sum_{\vecsite,j<k}\TrUU{jk}}\\
        &\times\prod_{\vecsite,i}\int_{\gaugegroup}\rmd\grpel_{\vecsite,i}\,\rot_{\vecsite,i}(\grpel_{\vecsite,i})\,\rme^{\gausscoef{t}\Tr{\grpel_{\vecsite,i}+\grpel_{\vecsite,i}^\dg}}\\
        &\times \rme^{-\frac{\iu\theta}{16\pi^2}\sum_{j<k}\levi_{ijk}\Tr{\left( \grpel_{\vecsite,i}-\grpel_{\vecsite,i}^\dg \right)\left( \Uplaq{jk}-\Uplaq{jk}^\dg \right)}}\\
        =&\rme^{\gausscoef{s}\sum_{\vecsite,j<k}\TrUU{jk}}\\
        &\times\prod_{\vecsite,i}\int\left( \prod_{b}\rmd\gpar^b_{\vecsite,i} \right) \rme^{\iu\sum_b \gpar_{\vecsite,i}^b\elmom_{\vecsite,i}^b}\\
        &\times \rme^{\gausscoef{t}\Tr{2\cos{\left( \sum_b \gpar^b_{\vecsite,i}\gen^b \right)}}}\\
        &\times \rme^{-\frac{\iu\theta}{16\pi^2}\sum_{j<k}\levi_{ijk}\Tr{2\iu\sin{\left( \sum_b \gpar^b_{\vecsite,i}\gen^b \right)}\left( \Uplaq{jk}-\Uplaq{jk}^\dg \right)}}.
    \end{split}
    \label{eq:transfer_matrix_group}
\end{equation}
In the $\tspace\to 0$ limit, the integral is dominated by $\gpar^{b}_{\vecsite,i}\approx0$.
Expanding it, we obtain:
\begin{equation}
\begin{split}
  \Tr\!\qty[2\cos\!\qty(\textstyle\sum_b \gpar^{b}\gen^{b})]
  &\!=\!2\Tr\id-\textstyle\sum_b(\gpar^{b})^{2}+\Ord{\gpar^{4}},\\
  \Tr\!\qty[\sin\!\qty(\textstyle\sum_b \gpar^{b}\gen^{b})\,\hat{O}]
  &\!=\!\textstyle\sum_b \gpar^{b}\,\Tr\!\qty[\gen^{b}\hat{O}]+\Ord{\gpar^{3}},
\end{split}
\end{equation}
where we used $\Tr[\gen^{b}\gen^{b'}]=\delta^{bb'}$.
We then find
\begin{equation}
    \begin{aligned}
        \transfer&\approx \rme^{\gausscoef{s}\sum_{\vecsite,j<k}\TrUU{jk}}\\
        &\phantom{{}\approx}\times\prod_{\vecsite,i}\int\left( \prod_{b}\rmd\gpar^b_{\vecsite,i} \right) \rme^{\iu\sum_b \gpar^b_{\vecsite,i}\elmom^b_{\vecsite,i}}\\
        &\phantom{{}\approx\prod_{\vecsite,i}}\times \rme^{-\gausscoef{t}\sum_b\gpar_{\vecsite,i}^b\gpar_{\vecsite,i}^b}\\
        &\phantom{{}\approx\prod_{\vecsite,i}}\times \rme^{\frac{\theta}{8\pi^2}\sum_{b}\gpar^b_{\vecsite,i}\sum_{j<k}\levi_{ijk}\Tr{\gen^b \left( \Uplaq{jk}-\Uplaq{jk}^\dg \right)}}\,,
    \end{aligned}
    \label{eq_transfer_matrix1}
\end{equation}
where the constant $2\Tr\id$ per link is absorbed in the prefactor.
The spatial plaquette term in \cref{eq_transfer_matrix1} is independent of the integration variables $\gpar_{\vecsite, i}^{b}$ and therefore appears only once, outside the product over links.

Combining the terms linear in $\gpar^{b}_{\vecsite,i}$ in the exponent of the integrand, we obtain
\begin{equation}
    \begin{split}
    \transfer\!=\!&\exp\!\qty[\gausscoef{s}
\sum_{\vecsite,j<k}\TrUU{jk}]
\prod_{\vecsite,i}\int\!\!\qty[
\prod_{b} \rmd\gpar_{\vecsite,i}^{b}]\!\times\\
&\times \exp\!\qty[\sum_{b}
\qty[-\gausscoef{t}(\gpar_{\vecsite,i}^{b})^{2}+
\gpar_{\vecsite,i}^{b}\qty[\iu\elmom_{\vecsite,i}^{b}
+\frac{\theta}{8\pi^{2}}\magn_{\vecsite,i}^{b}]]],
    \end{split}
\end{equation}
where we defined the lattice magnetic operator as explicitly anti-Hermitian, since $\Uplaq{kj}=\Uplaq{jk}^\dg$:
\begin{equation}
\begin{split}
\magn_{\vecsite,i}^{b}&=\sum_{j,k}\levi_{ijk}\TrlU{jk}\\
&=\sum_{j<k}\levi_{ijk}\Tr\!\qty[\gen^{b}\qty(\Uplaq{jk}-\Uplaq{jk}^{\dg})].
\end{split}
\label{eq_B_def}
\end{equation}
At this point, we can reintroduce the physical electric operator analogous to the one in \cref{eq_physical_electric_op} as
\begin{align}
\eleE_{\vecsite,i}^{b}&=\elmom_{\vecsite,i}^{b}-\iu\ttheta \magn_{\vecsite,i}^{b},&
\ttheta&\equiv\frac{\theta}{8\pi^{2}},
\label{eq_lattice_electricfield}
\end{align}
where $\ttheta$ is the combination in which all lattice results below are expressed.
\Cref{eq_lattice_electricfield} is the lattice counterpart of \cref{eq_physical_electric_op} divided by $\coupling^{2}$ \footnote{With the naive-continuum dictionary of \cref{sec:NaiveContinuumLimit}, where $\elmom^{b}_{\vecsite,i}\!\to\!-\!\lspace^{2}\elmom^{b}_{i}$ and $\magn^{b}_{\vecsite,i}\!\to\!-\!2\iu \lspace^{2}\magn^{b}_{i}$ [\cref{eq_app_Pilimit,eq_app_Blimit}], one finds $\eleE^{b}_{\vecsite,i}\!\to\!-\!\lspace^{2}\qty(\elmom^{b}_{i}\!+\!\frac{\theta}{4\pi^{2}}\magn^{b}_{i})\!=\!-\!\lspace^{2}\eleE^{b}_{i}/\coupling^{2}$. 
The lattice operators $\elmom$, $\magn$ and $\eleE$ are dimensionless and contain no coupling; at $\theta=0$, $\eleE=\elmom$ has integer eigenvalues for U(1). 
The factor $\coupling^{2}$ of \cref{eq_physical_electric_op} reappears as the prefactor of the electric energy, $\frac{\coupling^{2}}{2\lspace}\sum_{\vecsite,i,b}(\eleE^{b}_{\vecsite,i})^{2}\to\frac{1}{2\coupling^{2}}\int\!\rmd^{3}x\sum_{b}(\vefield^{b})^{2}$ [\cref{eq_app_result}].}.
Using this, the integral simplifies to
\begin{equation}
\begin{split}
    \transfer\!=\!&\exp\!\qty[\gausscoef{s}\!
\sum_{\vecsite,j<k}\TrUU{jk}]
\prod_{\vecsite,i}\int\!\!\qty[
\prod_{b} \rmd\gpar_{\vecsite,i}^{b}]\!\times\\
&\times
\exp\!\left[
-\gausscoef{t}
\sum_{b}
(\gpar_{\vecsite,i}^{b})^{2}+
\iu\sum_{b}
\eleE_{\vecsite,i}^{b}
\gpar_{\vecsite,i}^{b}
\right].
\end{split}
\end{equation}
We can then treat each "color"-$b$ component as an independent one-dimensional Gaussian integral
\begin{equation}
\int_{-\infty}^{\infty}\!\!\rmd\gpar\,
\rme^{-\gausscoef{}\gpar^{2}\mathbb{1}+\iu\eleE\gpar}\!=\!
\sqrt{\frac{\pi}{\gausscoef{}}}
\exp\!\qty(
-\frac{\eleE^{2}}{4\gausscoef{}}),
\end{equation}
with $\Re(\gausscoef{})\!>\!0$.
Then, the final transfer matrix reads
\begin{equation}
\begin{split}
\transfer&=\Kconst\exp\!
\qty[\gausscoef{s}\!\!\sum_{\vecsite,j<k}\!\!\TrUU{jk}\!
-\!\frac{\coupling^{2}\tspace}{2\lspace}
\sum_{\vecsite,i,b}(\eleE_{\vecsite,i}^{b})^{2}],
\end{split}
\end{equation}
where
\begin{equation}
\Kconst=\qty(\frac{2\pi \coupling^{2}\tspace}{\lspace})^{\Nvar/2}
\end{equation}
is a constant prefactor depending on the total number of integration variables (one for each lattice site, for each of the three lattice directions, and for each color index in the case of SU($\Ncol$)): $\Nvar=3\Nsites\Ngen$.
Since the prefactor is irrelevant for extracting the Hamiltonian and only contributes an additive constant, we can neglect it, as in Ref.~\cite{Kan2021Investigating3+1DTopological}.

\subsection{Route one: lattice Hamiltonian and the \texorpdfstring{$\theta^{2}$}{theta-squared}-term}
\label{sec:RouteOneHamiltonian}
With the transfer matrix in this form, we can read off the lattice Hamiltonian and identify the $\theta^{2}$-term omitted in Ref.~\cite{Kan2021Investigating3+1DTopological}. 
To read off the lattice Hamiltonian, we expand the square of the physical electric operator in \cref{eq_lattice_electricfield}. Since $\elmom^{b}_{\vecsite,i}$ and $\magn^{b}_{\vecsite,i}$ commute, because the plaquettes in the planes orthogonal to $i$ do not contain the link $(\vecsite,i)$, one obtains
\begin{equation}
\begin{split}
(\eleE_{\vecsite,i}^{b})^{2}=(\elmom_{\vecsite,i}^{b})^{2}
-2\iu\ttheta\,
\elmom_{\vecsite,i}^{b} \magn_{\vecsite,i}^{b}\!-\!\ttheta^{2}
(\magn_{\vecsite,i}^{b})^{2}.
\end{split}
\end{equation}
Substituting this back into the integral, we obtain
\begin{equation}
\begin{split}
\transfer&\!\propto\!\exp\!\Bigg[\!
-\frac{\coupling^{2}\tspace}{2\lspace}\!\sum_{\vecsite,i,b}
(\elmom_{\vecsite,i}^{b})^{2}
\!+\!\gausscoef{s}\!\!\!\sum_{\vecsite,j<k}\!\!\TrUU{jk}\\
&\quad+\frac{\iu\ttheta \coupling^{2}\tspace}{\lspace}
\sum_{\vecsite,i,b}
\elmom_{\vecsite,i}^{b}
\magn_{\vecsite,i}^{b}+\frac{\coupling^{2}\tspace\ttheta^{2}}{2\lspace}
\sum_{\vecsite,i,b}
(\magn_{\vecsite,i}^{b})^{2}\Bigg].
\end{split}
\end{equation}
Finally, identifying the transfer matrix as $\transfer \propto \rme^{-\tspace \ham}$, and absorbing the electric and plaquette terms into the Kogut--Susskind Hamiltonian
\begin{equation}
\begin{split}
\hamKS=&\frac{\coupling^{2}}{2\lspace}
\sum_{\vecsite,i,b}(\elmom_{\vecsite,i}^{b})^{2}\\
&-\frac{1}{2\coupling^{2}\lspace}\sum_{\vecsite,j<k}
\qty[\TrUU{jk}-2\Ncol\id],
\end{split}
\label{eq:HKS}
\end{equation}
we obtain the final Hamiltonian 
\begin{equation}
\begin{split}
\ham\!=&\hamKS\!-\!\frac{\iu\ttheta \coupling^{2}}{\lspace}
\sum_{\vecsite,i,b}
\elmom_{\vecsite,i}^{b}\magn_{\vecsite,i}^{b}
\!-\!\frac{\coupling^{2}\ttheta^{2}}{2\lspace}
\sum_{\vecsite,i,b}(\magn_{\vecsite,i}^{b})^{2}\\
\!=&\hamKS\!-\!\frac{\iu\theta \coupling^{2}}{8\pi^{2}\lspace}
\sum_{\vecsite,i,j,k,b}\levi_{ijk}
\elmom_{\vecsite,i}^{b}
\TrlU{jk}\\
&\!-\!\frac{\coupling^{2}}{2\lspace} 
\qty(\frac{\theta}{8\pi^{2}})^{2}
\sum_{\vecsite,i,b}
\qty[\sum_{j,k}\levi_{ijk}\TrlU{jk}]^{2}.
\end{split}
\label{eq_theta_corrections}
\end{equation}
Collecting the electric term of $\hamKS$ with the two $\theta$-dependent terms, the three contributions combine into a single square,
\begin{equation}
\hamE+\hamtheta=\frac{\coupling^{2}}{2\lspace}\sum_{\vecsite,i,b}
\qty[\elmom_{\vecsite,i}^{b}\!-\!
\iu\ttheta\,\magn_{\vecsite,i}^{b}]^{2}
\!=\!\frac{\coupling^{2}}{2\lspace}
\sum_{\vecsite,i,b}\qty[\eleE_{\vecsite,i}^{b}]^{2},
\label{eq_lattice_square}
\end{equation}
which is the lattice counterpart of \cref{eq:Hcanonical}: the correct lattice Hamiltonian is the Kogut--Susskind one with the canonical momentum replaced by the physical electric operator of \cref{eq_lattice_electricfield}. 
In Ref.~\cite{Kan2021Investigating3+1DTopological}, it was argued that the last term in \cref{eq_theta_corrections}, which is proportional to $\theta^{2}$, vanishes.
We now show that this is not the case.

The last term of \cref{eq_theta_corrections} can be explicitly written using $\sum_{i}\levi_{ijk}\levi_{ilm} \!=\!\delta_{jl}\delta_{km}\!-\!\delta_{jm}\delta_{kl}$ and the shorthand $\wtr{jk}\equiv\TrlU{jk}$, $\wtr{kj}=\Tr[\gen^{b}\Uplaq{jk}^{\dg}]$ for the two orientations of the plaquette in the plane $\{j,k\}$:
\begin{equation}
\begin{split}
&\sum_{i,b}\!\!\qty[\sum_{j,k}\levi_{ijk}\TrlU{jk}]^{2}
    \!\!\!\!\!=\!\!\sum_{b}\sum_{j,k}\wtr{jk}\qty(\wtr{jk}-\wtr{kj})\\
    &\quad=\sum_{b}\sum_{j<k}\qty(\wtr{jk}-\wtr{kj})^{2}\\
    &\quad=\sum_{b}\sum_{j<k}\Bigl(\Tr\!\bigl[\gen^{b}\bigl(\Uplaq{jk}-\Uplaq{jk}^{\dg}\bigr)\bigr]\Bigr)^{2},
\end{split}
\label{eq:pairsum}
\end{equation}
where the second line adds the two orientations of each plane, $\wtr{jk}(\wtr{jk}\!-\!\wtr{kj})\!+\!\wtr{kj}(\wtr{kj}\!-\!\wtr{jk})\!=\!(\wtr{jk}\!-\!\wtr{kj})^{2}$, which is allowed since $\wtr{jk}$ and $\wtr{kj}$ are functions of the same plaquette and commute. 
For U(1), with $\Uplaq{jk}\!=\!\rme^{\iu\plaqangle_{p}}$ for the plaquette $p$, $\wtr{jk}\!-\!\wtr{kj}\!=\!2\iu\sin\plaqangle_{p}$, so that the last term of \cref{eq_theta_corrections} equals $+\frac{2\coupling^{2}\ttheta^{2}}{\lspace}\sum_{p}\sin^{2}\plaqangle_{p}$: it is positive and vanishes only where the plaquette is real. 
Hence, the $\theta^{2}$-term does not vanish, and the correct lattice Hamiltonian in route one is given by the full expression in \cref{eq_theta_corrections}, which contains contributions proportional to both $\theta$ and $\theta^{2}$.
We take its naive continuum limit in \cref{sec:NaiveContinuumLimit}.

\subsection{Route two: direct discretization of the continuum Hamiltonian}
\label{sec:RouteTwo}
In route two, one instead discretizes the continuum Hamiltonian in \cref{eq:continuumHamiltonian} directly, as done in Ref.~\cite{Hidalgo2026LatticeQuantumChromodynamics}.
Replacing the canonical momentum, the magnetic operator in the term linear in $\theta$, and the squared magnetic operator by their standard lattice counterparts $\elmom^{b}_{\vecsite, i}$, $\magn^{b}_{\vecsite, i}$, and the plaquette term, respectively, one obtains
\begin{equation}
\begin{split}
\ham=&\frac{\coupling^{2}}{2\lspace}\sum_{\vecsite,i,b}(\elmom_{\vecsite,i}^{b})^{2} -\frac{\iu\theta \coupling^{2}}{8\pi^{2}\lspace}
\sum_{\vecsite,i,j,k,b}\!\!\levi_{ijk}
\elmom_{\vecsite,i}^{b} \TrlU{jk}\\
&-\!\frac{1}{2\lspace}\qty[\frac{1}{\coupling^{2}}
+\frac{\coupling^{2}\theta^{2}}{16\pi^4}]\!\sum_{\vecsite,j<k}\!\!\qty[\TrUU{jk}\!-\!2\Ncol\id].
\end{split}
\label{eq_theta_from_continuum}
\end{equation}
The two lattice Hamiltonians in \cref{eq_theta_from_continuum,eq_theta_corrections} differ only in their $\theta^{2}$ terms. 
For U(1), per plaquette, these are $2\coupling^{2}\ttheta^{2}\sin^{2}\plaqangle_{p}/\lspace$ (route one, \cref{eq:pairsum}) against $4\coupling^{2}\ttheta^{2}(1-\cos\plaqangle_{p})/\lspace$ (route two). 
They agree at $\Ord{\plaqangle_{p}^{2}}=\Ord{\lspace^{4}\fstr^{2}}$, which is all that survives the naive continuum limit, and differ by $-\coupling^{2}\ttheta^{2}\plaqangle_{p}^{4}/2\lspace+\dots$, an operator suppressed by a further factor $\lspace^{4}$, so that both approach the same naive continuum limit. 
This is shown explicitly in \cref{sec:NaiveContinuumLimit}, where the shifted square of \cref{eq_lattice_square} is expanded. 
At strong coupling, however, where $\plaqangle_{p}$ is uniformly distributed, the two $\theta^{2}$ terms differ at $\Ord{1}$: $\coupling^{2}\ttheta^{2}$ against $4\coupling^{2}\ttheta^{2}$ per plaquette (at $\lspace=1$), which gives the curvatures $\partial^{2}\Eplaq/\partial\ttheta^{2}=2\coupling^{2}$ and $8\coupling^{2}$ of the ground-state energy per plaquette of \cref{sec:EDresults}.

\section{Naive continuum limit of the lattice \texorpdfstring{$\theta$}{theta}-terms}
\label{sec:NaiveContinuumLimit}
In this section, we show that the $\theta$-dependent terms of the lattice Hamiltonian \cref{eq_theta_corrections}, obtained from the transfer matrix, reproduce the continuum expression \cref{eq:continuumHamiltonian} in the naive continuum limit $\lspace\!\to\!0$, which means $\sum_{\vecsite}\to \lspace^{-3}\!\int\!\rmd^{3}\vb{x}$. Consequently, the lattice site $\vecsite$ becomes $\vb{x}=a_s\vecsite$.
Throughout, we use the anti-Hermitian lattice magnetic field
\begin{equation}
\magn_{\vecsite,i}^{b}=\sum_{j,k}\levi_{ijk}\TrlU{jk},
\label{eq_app_Bdef}
\end{equation}
already introduced in \cref{sec:TransferMatrix}.

\subsection{Route one}
For route one, we start from the completed square of \cref{eq_lattice_square}: its naive continuum limit follows from the standard expansion of the plaquette operator,
$\Uplaq{jk}=\exp\!\qty[\iu\lspace^{2}\fstrh_{jk}+\Ord{\lspace^{3}}]$, with
\begin{equation}
\fstrh_{jk}=\partial_{j}\vecpoth_{k}-\partial_{k}\vecpoth_{j}+\iu\comm{\vecpoth_{j}}{\vecpoth_{k}},
\quad
\fstrh_{jk}=\sum_{b}\fstrh_{jk}^{b}\gen^{b}.
\label{eq_app_Fdef}
\end{equation}
Inserting this into \cref{eq_app_Bdef} and using $\Tr\!\qty[\gen^{b}\gen^{b'}]\!=\!\delta^{bb'}$ gives
\begin{equation}
\begin{split}
\magn_{\vecsite,i}^{b}
&=\sum_{j,k}\levi_{ijk}\Tr\!\qty[\gen^{b}\rme^{\iu\lspace^{2}\fstrh_{jk}+\Ord{\lspace^{3}}}]\\
&=\sum_{j,k}\levi_{ijk}\Tr\!\qty[\gen^{b}\qty(\id+\iu\lspace^{2}\fstrh_{jk}+\Ord{\lspace^{3}})]\\
&=\iu\lspace^{2}\sum_{j,k}\levi_{ijk}\Tr\!\qty[\gen^{b}\gen^{b'}]\fstrh_{jk}^{b'}+\Ord{\lspace^{3}}\\
&=\iu\lspace^{2}\sum_{j,k}\levi_{ijk}\fstrh_{\vecsite,jk}^{b}+\Ord{\lspace^{3}},
\end{split}
\label{eq_app_Bexpansion}
\end{equation}
where the identity term drops out of the sum since $\sum_{j,k}\levi_{ijk}=0$ for both groups: the two orientations of each plaquette cancel ($\Tr\gen^{b}=0$ would not suffice, since it fails for U(1), where $\gen=1$). 
Identifying the continuum magnetic operator through
$\sum_{j,k}\levi_{ijk}\fstrh_{\vecsite,jk}^{b}=-2\magn_{i}^{b}(\vb{x})$, we find
\begin{equation}
\magn_{\vecsite,i}^{b}\;\longrightarrow\;-2\iu\lspace^{2}\magn_{i}^{b}(\vb{x})+\Ord{\lspace^{3}}.
\label{eq_app_Blimit}
\end{equation}

For the conjugate momentum, matching the lattice and continuum commutation relations fixes
\begin{equation}
\elmom_{\vecsite,i}^{b}\;\longrightarrow\;-\lspace^{2}\,\elmom_{i}^{b}(\vb{x}).
\label{eq_app_Pilimit}
\end{equation}
Substituting \cref{eq_app_Blimit,eq_app_Pilimit} into \cref{eq_lattice_square} and replacing the lattice sum by an integral, yields
\begin{equation}
\begin{split}
\hamE\!+\!\hamtheta
&\!\underset{\lspace\to0}{\approx}\!\frac{\coupling^{2}}{2\lspace^{4}}\int\!\!\rmd^{3}x\!\sum_{i,b}\!\!
\qty[-\lspace^{2}\elmom_{i}^{b}\!+
\!\lspace^{2}\ttheta\sum_{j,k}\levi_{ijk}\fstrh_{\vecsite,jk}^{b}]^{2}\\
&=\frac{\coupling^{2}}{2}\int\!\rmd^{3}x\sum_{i,b}
\qty(\elmom_{i}^{b}(\vb{x})+\frac{\theta}{4\pi^{2}}\magn_{i}^{b}(\vb{x}))^{2},
\end{split}
\label{eq_app_result}
\end{equation}
where squaring the bracket produces $\lspace^4$, canceling the prefactor $\lspace^{-4}$, and $2\ttheta=\theta/(4\pi^{2})$ by \cref{eq_lattice_electricfield}. 
The lattice $\theta$-terms of \cref{eq_theta_corrections} therefore combine into precisely the shifted, squared canonical momentum of \cref{eq:continuumHamiltonian}, confirming that the transfer-matrix Hamiltonian has the correct naive continuum limit.

\subsection{Route two}
\label{sec:NCL_RouteTwo}
We now turn to route two, i.e., the lattice Hamiltonian in \cref{eq_theta_from_continuum} obtained by directly discretizing the continuum Hamiltonian. 
Written in terms of the lattice magnetic operators of \cref{eq_app_Bdef}, its electric and $\theta$-dependent terms read
\begin{equation}
    \begin{aligned}
        \hamE +& \hamtheta = \frac{\coupling^2}{2\lspace}\sum_{\vecsite}\Bigg[\sum_{i,b}\qty[\qty[\elmom^b_{\vecsite,i}]^2-2\iu\ttheta\,\elmom^{b}_{\vecsite,i}\magn^{b}_{\vecsite,i}]\\
        &\quad-4\ttheta^{2}\sum_{j<k}\Bigl(\TrUU{jk}-2\Ncol\id\Bigr)\Bigg]\,.
    \end{aligned}
\end{equation}
Compared with route one, \cref{eq_lattice_square}, the only difference is in the term proportional to $\theta^{2}$: route two contains the plaquette operator instead of the squared lattice magnetic field.
The difference to \cref{eq_lattice_square} is the term proportional to $\ttheta^2$.
However, using the same small-$a$ expansion as in \cref{eq_app_Bexpansion}, one obtains
\begin{equation}
    \begin{aligned}
        &\sum_{j<k}\Tr\!\qty[\Uplaq{jk}+\Uplaq{jk}^\dg]\\
        &\quad=\sum_{j<k}\Bigl(2\Tr\id-\lspace^4\sum_b\bigl(\fstrh_{jk}^b\bigr)^2\Bigr)+\Ord{\lspace^5}\\
        &\quad=6\Ncol-\lspace^4\sum_b \vbfieldh^b\cdot\vbfieldh^b+\Ord{\lspace^5}\,,
    \end{aligned}
    \label{eq_app_plaq_expansion}
\end{equation}
where the continuum fields are evaluated at $\vb{x}$, we used
$\Tr[\gen^b\gen^{b'}]\!=\!\delta^{bb'}$ and, from $\fstrh_{jk}\!=\!-\!\levi_{jkl}\bfieldh_l$,
$\sum_{j<k}(\fstrh^b_{jk})^2\!=\!\vbfieldh^b\cdot\vbfieldh^b$; here $\Tr\id\!=\!\Ncol$ ($=\!1$ for U(1)).
Inserting this into the $\theta^2$-term and using
$\sum_{\vecsite}\to \lspace^{-3}\!\int\!\rmd^3x$ gives
\begin{equation}
\begin{split}
&-\frac{\coupling^2\theta^2}{32\pi^4 \lspace}\sum_{\vecsite,j<k}\Tr\!\qty[\Uplaq{jk}+\Uplaq{jk}^\dg]\\
&\quad\xrightarrow{\lspace\to0}\;\const+\frac{1}{2}\,\frac{\coupling^2\theta^2}{16\pi^4}\int\!\rmd^3x\sum_b\vbfieldh^b\cdot\vbfieldh^b ,
\end{split}
\label{eq_app_theta2_limit}
\end{equation}
Consequently, after dropping the constant term, we obtain the same naive continuum limit as in \cref{eq_app_result}.

\section{Exact Diagonalization of the Hamiltonian}
\label{sec:EDresults}

\begin{figure*}[t]
    \centering
    \includegraphics[width=\textwidth]{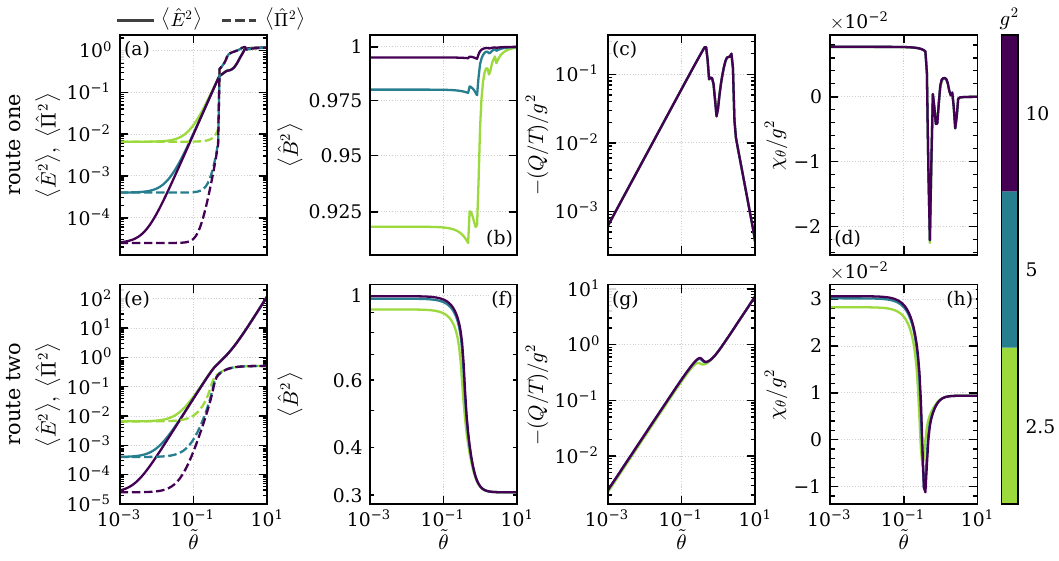}
    \caption{Exact diagonalization of the Hamiltonians in \textit{route one} and \textit{route two}. The observables are shown as defined in \cref{eq:Qchi,r12,r13,r21,r22} in dependence of $\tilde\theta=\theta/8\pi^2$. We consider three couplings $g^2$ in the range $2.5$ to $10$. The upper row (a)-(d) shows the results for \textit{route one}, while (e)-(h) presents \textit{route two}. As shown in \cref{app:truncation}, truncation effects become increasingly relevant for smaller couplings $g^2$ and grow with $\tilde\theta$, becoming of order one for $\tilde\theta \gtrsim 10^{-1}$--$1$ for all couplings considered, in particular for route two. }   \label{fig:EDresults}
\end{figure*}

A central result of Ref.~\cite{Kan2021Investigating3+1DTopological} was the exact diagonalization shown in its Fig.~2, where a transition at $\ttheta\approx\pm0.333$ was observed in the topological charge $\avg{\hat{\topcharge}}$, the conjugate momentum $\avg{\momsq}$ (mislabeled there as the electric field $\avg{\varepsilon^{2}}$), and the plaquette $\avg{\magsq}$, with $\ttheta=\theta/8\pi^{2}$ as in \cref{eq_lattice_electricfield}.
The updated derivation above modifies the definitions of the topological charge, topological susceptibility, and, likewise, the Casimir and the magnetic energy operators. 
As for the first two quantities, the Hellmann--Feynman theorem and the Legendre transform of \cref{sec:TheContinuum}, for which $\partial\ham/\partial\theta$ at fixed canonical variables is minus the integrated topological charge density, give
\begin{equation}
\begin{aligned}
\frac{\topcharge}{\Ttime} &=-\pdv{\Egs}{\theta}=-\frac{\Nplaqs}{8\pi^{2}}\pdv{\Eplaq}{\ttheta},\\
\topsusc &=\frac{1}{\Nplaqs}\pdv[2]{\Egs}{\theta}=\frac{1}{64\pi^{4}}\pdv[2]{\Eplaq}{\ttheta},
\end{aligned}
\label{eq:Qchi}
\end{equation}
where $\Ttime$ is the extent of the Euclidean time direction, $\Egs$ is the ground-state energy, $\Nplaqs$ the number of spatial plaquettes, and $\Eplaq\!=\!\Egs/\Nplaqs$ the ground-state energy per plaquette, in units of $1/\lspace$.
\Cref{fig:EDresults} shows the per-plaquette derivatives $\partial\Eplaq/\partial\ttheta\!=\!-\!(8\pi^{2}/\Nplaqs)\,\topcharge/\Ttime$ and $\partial^{2}\Eplaq/\partial\ttheta^{2}=64\pi^{4}\topsusc$, which are of order one on the single cube ($\Nplaqs=24$).
Correspondingly, the definition of the electric and the magnetic energy operators depends on the lattice Hamiltonian under consideration: either \cref{eq_theta_corrections}, referred to as \emph{route one} below, or \cref{eq_theta_from_continuum}, following Ref.~\cite{Hidalgo2026LatticeQuantumChromodynamics} and referred to as \emph{route two}.
For \emph{route one} we have:
\begin{align}
  \casimir &\!=\!\frac{1}{2\Nplaqs}\sum_{\vecsite,i,b}
      \qty(\elmom_{\vecsite,i}^{b})^{2}\!-\!\frac{\iu\ttheta}{\Nplaqs}\sum_{\vecsite,i,j,k,b}\!\!\!\levi_{ijk}\,
      \elmom_{\vecsite,i}^{b}\,\TrlU{jk}\nonumber\\
    &\quad -\frac{\ttheta^{2}}{2\Nplaqs}\sum_{\vecsite,i,b}
      \qty[\sum_{j,k}\levi_{ijk}\TrlU{jk}]^{2},\label{r12}\\
    \magsq &= \frac{1}{2\Nplaqs}\sum_{\vecsite,j<k}\Bigl(2\Ncol\id-\TrUU{jk}\Bigr)\label{r13}
\end{align}
\idest, the electric and $\theta$-dependent energy, $(\hamE+\hamtheta)\lspace/\coupling^{2}$, and the magnetic energy, $\hamB\coupling^{2}\lspace$, per plaquette; $\casimir$ is the average of the squared physical electric operator of \cref{eq_lattice_electricfield} over the links, and $\momsq$ denotes its first term alone.
For \emph{route two}, they read
\begin{equation}
\begin{split}
  \casimir =& \frac{1}{2\Nplaqs}\sum_{\vecsite,i,b}
      \qty(\elmom_{\vecsite,i}^{b})^{2}\\
  & -\frac{\iu\ttheta}{\Nplaqs}\sum_{\vecsite,i,j,k,b}\levi_{ijk}
      \elmom_{\vecsite,i}^{b}\TrlU{jk}\\
  & -\frac{2\ttheta^{2}}{\Nplaqs}\sum_{\vecsite,j<k}\qty(\TrUU{jk}-2\Ncol\id),
\end{split}
\label{r21}
\end{equation}
\begin{equation}
  \magsq=\frac{1}{2\Nplaqs}\sum_{\vecsite,j<k}\qty(2\Ncol\id-\TrUU{jk}).
  \label{r22}
\end{equation}
The two lattice Hamiltonians agree in the continuum but differ in their discretization. 
The first, derived from the transfer matrix of the discretized Lagrangian, additionally contains the new operator proportional to $\theta^2$ shown in \cref{eq_theta_corrections} (\textit{route one}). 
The second, corresponding to \cref{eq:continuumHamiltonian}, leaves the operator content unchanged but rescales the magnetic term prefactor (\textit{route two}). 
We present and compare their exact diagonalization in \cref{fig:EDresults} over the same parameter range and gauge-field truncation $|\elmom|\le\gtl$, with $\gtl=2$ (the $\gtl=1$ data are compared in \cref{app:truncation}).

The Hamiltonians of both routes behave differently from the original formulation in Ref.~\cite{Kan2021Investigating3+1DTopological}. 
Generally, the behavior splits into small-$\ttheta$ and large-$\ttheta$ regions, with the boundary at $\tilde\theta\approx10^{-1}$. 
The large-$\tilde\theta$ region is strongly affected by truncation effects (see \cref{app:truncation}).

In the small-$\tilde\theta$ region, most observables closely follow the expected behavior. As seen in \cref{fig:EDresults} (a) and (e), $\langle \hat E^2\rangle$ displays a linear increase with slope $2$ in the double-logarithmic plot for both routes. This reflects the proportionality to $\tilde\theta^2$ expected from \cref{r12,r21}, since $\hat{\Pi}^2$ dominates and is minimized. Consequently, the expectation value of the magnetic operator in panels (b) and (f) remains constant. The remaining observables are derivatives of the ground-state energy. Firstly, the topological charge per unit time is the first derivative, so its proportionality to $\tilde\theta$ appears as a linear increase with slope $1$ in the double-logarithmic plot. Secondly, the topological susceptibility is the second derivative and is therefore constant in this region.

In the large-$\tilde\theta$ region, the two routes differ: for \textit{route one}, the term $\bigl(\hat U-\hat{U}^\dagger\bigr)^2$ dominates, whereas for \textit{route two}, $\hat{U}+\hat{U}^\dagger$ dominates and is minimized. Since the plaquette terms dominate in both routes, panels (a) and (e) show a plateau in $\langle \hat\Pi^2\rangle$, which is due to the truncation effect discussed in \cref{app:truncation}. The difference between the routes becomes apparent in the magnetic field. For \textit{route one}, $\langle \hat U +\hat{U}^\dagger\rangle$ equals $0$, leading to a constant expectation value of the magnetic operator of $1$ at all couplings. In contrast, for \textit{route two}, the plaquette expectation value reaches $1$, leading to a vanishing magnetic field expectation value at all couplings. 
In the continuum, the dominant term of \textit{route one}, $\bigl(\hat U-\hat{U}^\dagger\bigr)^2$, also becomes the square of the magnetic field, which resolves this difference.
For both the topological charge per unit time and the topological susceptibility, truncation effects yield different results for the two routes, making it difficult to draw conclusions about the physics in this region.

\section{\texorpdfstring{Continuum limit in the presence of a $\theta$-term}{Continuum limit in the presence of a theta-term}}
\begin{figure}
    \centering
    \includegraphics[width=1\columnwidth]{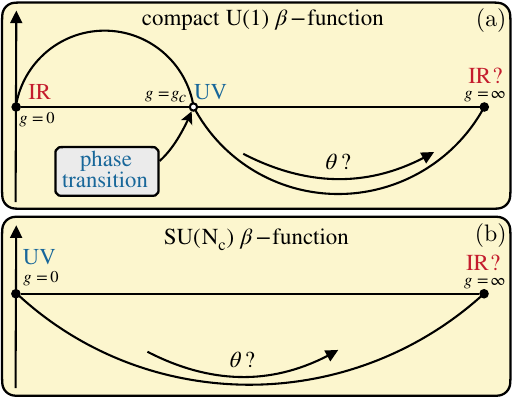}
    \caption{ Schematic explanation of the conjectured effect of the $\theta$-term on the $\beta$-function of both (3+1)D compact U(1) and SU($\Ncol$) LGTs \cite{Diamantini2026UniversalConfiningStrings}. Top panel: in the Abelian case, aside from the known IR fixed point at $\coupling=0$ and a UV fixed point at finite coupling $\coupling=\coupling_{c}$ where the $\beta$-function encounters a phase transition (of debated type, see Ref.~\cite{Torres:2024dpp} and references therein), the $\theta$-term should induce another IR fixed point at $\coupling\to\infty$. 
    Bottom panel: in the SU($\Ncol$) case, where the UV fixed point at $\coupling=0$ corresponds to asymptotic freedom, the $\theta$-term should induce another IR fixed point at $\coupling\to\infty$.}
    \label{fig_betafunction}
\end{figure}

In non-Abelian LGTs, the continuum limit is normally taken at $g^2\to0$, the ultraviolet (UV) Gaussian fixed point of the $\beta$-function associated with asymptotic freedom. 
The $\beta$-function is believed to remain negative and to decrease further with increasing coupling, and at distances larger than $1/\Lambda_{\rm gauge}$ (with $\Lambda_{\rm gauge}=\Lambda_{\rm QCD}$ for SU(3)) the theory is described by an effective string theory; see Ref.~\cite{Brandt2016EffectiveStringDescription} for a review. 
Nothing, however, rules out a second, infrared (IR) fixed point at strong coupling, if the $\beta$-function turns around and either approaches zero at infinite coupling or crosses zero again at finite coupling. 
In particular, a topological $\theta$-term could cause this, as sketched in \cref{fig_betafunction}(b) for SU($\Ncol$). 
In compact QED, the Gaussian fixed point is IR, so such a scenario additionally requires an intermediate UV fixed point [\cref{fig_betafunction}(a)]. 
This fixed point corresponds to the known phase transition at finite coupling, whose order is still debated (see Ref.~\cite{Torres:2024dpp} and references therein). 

If a gauge theory has a strong-coupling fixed point, the continuum theory there is a fundamental rather than an effective string theory. 
An example is the string theory of Refs.~\cite{Diamantini1999UniversalityClassConfining, Diamantini1999StringsNegativeStiffness}, which, in an expansion in the number $D$ of Euclidean space-time dimensions, is stabilized by a finite string width rather than by a critical number of dimensions. 

In Ref.~\cite{Diamantini2026UniversalConfiningStrings}, compact QED with a $\theta$-term was considered in the path-integral Villain formulation. In the large-$D$ limit it was found that, in the presence of a $\theta$-term, a continuum limit exists at \emph{strong} coupling $\!1/g^2\to0$, and that this limit describes the string universality class~\cite{Diamantini1999UniversalityClassConfining, Diamantini1999StringsNegativeStiffness}. 
In the confining phase, magnetic monopoles condense and the low-energy degrees of freedom are those of a massive antisymmetric tensor field $\tensorfield_{\mu\nu}$, whose mass $m$ is the inverse screening length of the condensate. 
The essential point is how this mass scales with the coupling.
Without a $\theta$-term one finds
\begin{equation}
  \mgap = \frac{\fugacity\cutoff}{\coupling} \;,
\end{equation}
where $\cutoff \sim 1/a$ is the Euclidean lattice cutoff and $\fugacity \sim \rme^{-{\rm{const}}/\coupling^{2}}$ is the monopole fugacity, which tends to one at strong coupling.
The mass gap in units of the cutoff therefore \emph{vanishes} as $1/\coupling^{2}\to0$: the condensate becomes infinitely soft, the effective string tension it induces diverges in lattice units, and no continuum limit can be taken at strong coupling. 
In this case, the only continuum limit is a Gaussian theory at $1/\coupling^{2}\to\infty$. 
With a $\theta$-term, however, the monopoles acquire an electric charge $\coupling\theta/2\pi$ via the Witten effect \cite{Witten1979DyonsCharge}, the condensate is dyonic, and the mass formula becomes
\begin{align}
  \mgaptheta&=\frac{\coupling \fugacity \cutoff}{2\pi}\abs{\frac{\theta}{2\pi}+\frac{2\pi\iu}{\coupling^2}},&
  \mgaptheta&\xrightarrow{\;1/\coupling\to 0\;}\; \frac{\coupling\,\theta\,\cutoff}{4\pi^2},
  \label{eq:mtheta}
\end{align}
so that the dependence on the coupling is reversed: for any $\theta \neq 0$, the mass gap in units of the cutoff \emph{grows} with $\coupling$ once $\coupling^{2}\gtrsim4\pi^{2}/\theta$, where the first term under the modulus dominates, and diverges as $1/\coupling \to 0$.
The heavy field $\tensorfield_{\mu\nu}$ can then be integrated out exactly, and what remains is an action for the two-dimensional surfaces to which $\tensorfield_{\mu\nu}$ couples, the world-sheets swept out by the electric flux tubes.
In the strong-coupling expansion of the lattice theory, these are the same surfaces that appear in the expansion of the Wilson loop; here they become the fundamental variables.

\label{sec:ContinuumLimit}

The continuum limit can then be taken at strong coupling in the same way as for any lattice model: one must identify a physical length that diverges in lattice units. 
For the usual $1/ \coupling \to \infty$ limit, this is the correlation length set by asymptotic freedom. 
Here, it is the flux-tube thickness, $1/\thickness$, which is the only scale that survives after $\tensorfield_{\mu\nu}$ has been integrated out.
As $1/ \coupling \to 0$ one has $M a \to 0$ so that the continuum limit can be taken on a trajectory on which $M$ remains finite, in complete analogy with the tuning of the coupling $\coupling(\lspace)$ in asymptotically free theories, with $M$ playing the role of the dual to $\Lambda_{\rm gauge}$ by dimensional transmutation, i.e., the scale below which the string description becomes non-perturbative. The world-sheet theory at this critical point is a string theory with a finite intrinsic
thickness $1/M$: at distances much larger than $1/M$ it reduces to the Nambu-Goto string with its linear potential and universal L\"uscher correction, while at distances comparable to $1/M$ the finite thickness
gives calculable corrections to the quark potential and the Regge intercept~\cite{Diamantini2026UniversalConfiningStrings}. In this sense, the $\theta$-term generates a strong-coupling fixed point of compact QED, where the continuum limit describes a fundamental string theory. 

It would be extremely interesting to compare these theoretical predictions made using the Villain approximation in the Euclidean large-$D$ limit with ab initio lattice simulations using the Kogut-Susskind Hamiltonian with a $\theta$-term in $D=3+1$, for both Abelian and non-Abelian gauge groups. Unfortunately, the available lattices in this work are still too small to address these points. 
We will address the issue of a possible strong-coupling fixed point due to the $\theta$-term in a forthcoming publication. 

\section{Discussion and Conclusions}
\label{sec:Conclusions}
In this paper, we revisited the Hamiltonian formulation of the topological
$\theta$-term in (3+1)D LGTs, motivated by the recent
renewed interest in this topic~\cite{Hidalgo2026LatticeQuantumChromodynamics,Cataldi2026Simulating3+1DSU2,Lin2026SU3YangMillsTheta}.
First, we corrected the transfer-matrix derivation of Ref.~\cite{Kan2021Investigating3+1DTopological}.
The resulting lattice Hamiltonian contains, in addition to the term linear in
$\theta$, a term proportional to $\theta^{2}$, which was erroneously argued to
vanish in Ref.~\cite{Kan2021Investigating3+1DTopological}. This term is also present in the continuum
Hamiltonian, where the electric and $\theta$-dependent contributions combine
into the square of the shifted canonical momentum.

Second, we compared this lattice Hamiltonian (route one) with the one obtained
by directly discretizing the continuum Hamiltonian (route two), as done in
Ref.~\cite{Hidalgo2026LatticeQuantumChromodynamics}. The two differ only
in their $\theta^{2}$-dependent magnetic terms and agree in the naive continuum
limit. On the lattice, however, they constitute different discretizations
whose artifacts can differ at finite lattice spacing.

Third, we repeated the exact-diagonalization study of Ref.~\cite{Kan2021Investigating3+1DTopological}
for a pure compact U(1) theory on a single cube for both Hamiltonians and
extended it to the topological susceptibility.

We do not reproduce the transition at $\tilde\theta\approx 0.333$ reported in Ref.~\cite{Kan2021Investigating3+1DTopological}. 
Overall, the results are dominated by the newly added $\tilde\theta^2$ term. Comparisons with the original work are challenging because we have corrected the definitions of the observables, which significantly changes their behavior. 
We find that $\langle\hat E^2\rangle$ is proportional to $\tilde\theta^2$ until the new squared term dominates, at which point truncation artifacts make it difficult to draw physical conclusions. 
The topological charge per unit time and the topological susceptibility, being derivatives of the ground-state energy, show linear and constant behavior, respectively. While no clear transition is evident, the linear behavior of the topological charge per unit time develops a peak at $\tilde\theta\approx0.3$--$0.4$.

Given the small system size, these results should be regarded as a
qualitative illustration of the differences between the two formulations
rather than as statements about the continuum theory.

Fourth, we discussed the recent proposal of Ref.~\cite{Diamantini2026UniversalConfiningStrings}, according to
which a $\theta$-term in compact QED gives rise to a continuum limit at strong
coupling, described by a string theory with finite intrinsic thickness. While the lattices accessible in this work are too small to test this prediction, we will investigate the possible strong-coupling fixed point induced by the $\theta$-term in a forthcoming publication.

Our results leave several questions open, which we plan to address in future work on larger lattices: 
(i) which of the two discretizations has smaller lattice artifacts; 
(ii) whether the $2\pi$-periodicity in $\theta$, which our lattice $\theta$-term breaks, is recovered towards the continuum; 
(iii) the nature of the phase transition expected at $\theta=\pi$; and 
(iv) whether the strong-coupling continuum limit of Ref.~\cite{Diamantini2026UniversalConfiningStrings} exists in $D=3+1$, beyond the Villain formulation and the large-$D$ approximation used there. 
A natural next step is to extend the numerical study to non-Abelian gauge groups and dynamical matter, eventually towards (3+1)D QCD with a $\theta$-term. 
Tensor networks~\cite{Magnifico2021LatticeQuantumElectrodynamics}, neural quantum states~\cite{Luo2022GaugeEquivariantNeural, Chen2022Simulating2+1DLattice, Spriggs2026AccurateGroundStates, Rouxinol2026NeuralQuantumStates}, and, in the long run, quantum simulations are well suited for these studies, since none of them suffers from the sign problem caused by the $\theta$-term.

\section*{Acknowledgments}
The authors thank Joshua Lin, Jane Kim, Luis Hidalgo, Stefan K\"uhn, Luca Dellantonio, and Simran Singh for insightful discussions. 
This project was supported by the Deutsche Forschungsgemeinschaft (DFG, German Research Foundation) as part of the CRC 1639 NuMeriQS -- project no.\ 511713970 and under Germany's Excellence Strategy -- Cluster of Excellence ``Color meets Flavor'' (CmF) EXC 3107 -- 533766364 and Cluster of Excellence ``Matter and Light for Quantum Computing'' (ML4Q) EXC 2004/2 -- 390534769. 
This work was supported by
the European Union
via the Horizon Europe Framework
Programme under the ERA Chair scheme (Grant
Agreement No. 101087126),
and via the Quantum Flagship project PASQuanS2.1.

This work is part of the Quantum Computing for High-Energy Physics (QC4HEP) working group. 
The authors gratefully acknowledge the granted access to the Marvin cluster hosted by the University of Bonn. In this work, Claude Opus 5.5 by Anthropic was used to polish and reformulate text drafted by the authors, and to assist with code development. All output was reviewed and verified by the authors, who take full responsibility for the content of this work.

\clearpage
\bibliography{references}
\appendix
\crefalias{section}{appendix}
\crefalias{subsection}{subappendix}
\crefalias{subsubsection}{subsubappendix}

\section{Gauge field truncation effects}
\label{app:truncation}
Truncating the eigenvalues of the electric operator to $\abs{\elmom_{\vecsite,i}}\le\gtl$ affects the two routes differently, because the $\theta^{2}$ term in route one is quadratic in the plaquette operators.
In the truncated versions of the theories, all terms of the square are important:
\begin{equation}
    \qty[\Uplaq{jk}-\Uplaq{jk}^{\dg}]^{2}\!=\!\Uplaq{jk}^{2}\!-\!\Uplaq{jk}\Uplaq{jk}^{\dg}-\Uplaq{jk}^{\dg}\Uplaq{jk}\!+\!\Uplaq{jk}^{\dg 2}.
\end{equation}
In the full U(1) gauge group, $\para_{\vecsite,i}\para_{\vecsite,i}^{\dg} \!=\!\para_{\vecsite,i}^{\dg}\para_{\vecsite,i}\!=\!\id$ for every link operator, but restricting the eigenvalues of $\elmom_{\vecsite,i}$ to $\{-\gtl,\dots,\gtl\}$ turns $\para_{\vecsite,i}$ into a \emph{finite} shift that can no longer lower the
bottom state nor raise the top, $\para_{\vecsite,i}\ket{-\gtl}\!=\!0$, $\para_{\vecsite,i}^{\dg}\ket{\gtl}\!=\!0$, so
\begin{equation}
\para_{\vecsite,i}\para_{\vecsite,i}^{\dg}=\id-\ket{\gtl}\bra{\gtl},\quad
\para_{\vecsite,i}^{\dg}\para_{\vecsite,i}=\id-\ket{-\gtl}\bra{-\gtl}.
\end{equation}
Two consequences: (i) $\para_{\vecsite, i}$ is a partial isometry, the defect being a rank-one projector onto the boundary electric-field state; (ii) $[\para_{\vecsite, i},\para_{\vecsite, i}^{\dg}]=\ket{-\gtl}\bra{-\gtl}-\ket{\gtl}\bra{\gtl}\neq0$,
whereas it vanished in the full theory. 
The same holds for the plaquette operators. 
Powers of a shift are truncated exactly, $(\projtrunc\Uplaq{jk}\projtrunc)^{2} =\projtrunc\Uplaq{jk}^{2}\projtrunc$ with $\projtrunc$ the projector on $\abs{\elmom}\le\gtl$ on every link, so the double shifts $\Uplaq{jk}^{2}$ and $\Uplaq{jk}^{\dg2}$ are not the problem; the products $\Uplaq{jk}\Uplaq{jk}^{\dg}$ and $\Uplaq{jk}^{\dg}\Uplaq{jk}$, instead, are no longer the identity. 
Consequently
\begin{equation}
\qty[\Uplaq{jk}-\Uplaq{jk}^{\dg}]^{2}\bigg|_{\rm tr}\!\!\!=\projtrunc\qty[\Uplaq{jk}-\Uplaq{jk}^{\dg}]^{2}\projtrunc\!+\!\projedge{+}\!+\!\projedge{-},
\label{eq_app_trunc_square}
\end{equation}
where $\projedge{+}$ ($\projedge{-}$) projects onto the configurations in which $\Uplaq{jk}$ ($\Uplaq{jk}^{\dg}$) would move a link of the plaquette $p$ beyond the cutoff. 
The truncated route-one Hamiltonian is therefore the projection of the full one minus $(\coupling^{2}\ttheta^{2}/2\lspace)\sum_{p}(\projedge{+}+\projedge{-})$: it is not variational, and it favors configurations at the cutoff (see \cref{sec:EDresults}).
Route two contains $\Uplaq{jk}$ only linearly, so its truncated Hamiltonian is the projection $\projtrunc\ham\projtrunc$ and its energies are variational.

\begin{figure}[ht]
    \centering
    \includegraphics[width=\linewidth]{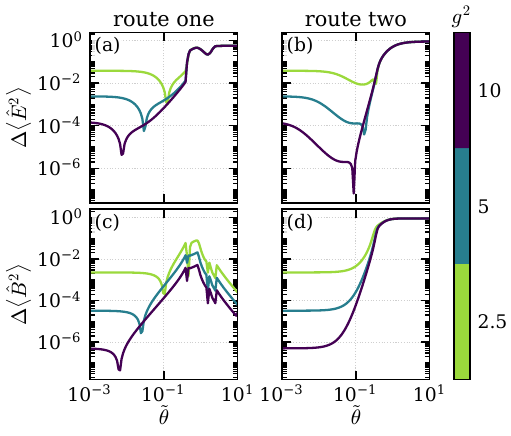}
    \caption{ 
    Exact diagonalization of the Hamiltonians for both routes at the truncations $\gtl\!=\!1$ and $\gtl\!=\!2$.  
    The figure shows the relative differences in the expectation values of the electric and magnetic operators between the two lowest truncations, $\Delta\avg{\casimir}=|\avg{\casimir}_{\gtl\!=\!2}-\avg{\casimir}_{\gtl\!=\!1}|/\avg{\casimir}_{\gtl=2}$ and $\Delta\avg{\magsq}=|\avg{\magsq}_{\gtl\!=\!2}-\avg{\magsq}_{\gtl\!=\!1}|/\avg{\magsq}_{\gtl\!=\!2}$. 
    (a) and (c) are \textit{route one}, while (b) and (d) show \textit{route two}.}
    \label{fig:Truncation}
\end{figure}

These truncation effects are also evident numerically. 
Comparing the difference in the electric and magnetic fields between $\gtl=1$ and $\gtl=2$ in \cref{fig:Truncation}, we see that truncation is most noticeable at small coupling or large $\tilde\theta$. 
For strong coupling, the difference is small at small $\tilde\theta$.
\end{document}